\documentclass[conference]{IEEEtran}
\IEEEoverridecommandlockouts
\usepackage{cite}
\usepackage{amsmath,amssymb}
\usepackage{graphicx}
\usepackage{booktabs}
\usepackage{multirow}
\usepackage{xcolor}
\usepackage{textcomp}
\usepackage{url}
\usepackage{algorithm}
\usepackage{algpseudocode}
\algrenewcommand\algorithmicrequire{\textbf{Input}}
\graphicspath{{figures/}}

\newcommand{\us}{\,\textmu s}
\newcommand{\sys}{PULSE}

\begin{document}
\bstctlcite{IEEEexample:BSTcontrol}

\title{PULSE: Real-Time Flagging of Patch-Induced Stop-Sign Misses in Autonomous Vehicles}

\author{\IEEEauthorblockN{Tahmid Hasan Sakib\textsuperscript{1}, Abhijeet Solanki\textsuperscript{1}, Syed Rafay Hasan\textsuperscript{1}, Terry Guo\textsuperscript{2}, and Syed Ali Asad Rizvi\textsuperscript{1}}
\IEEEauthorblockA{\textsuperscript{1}Department of Electrical and Computer Engineering, \textsuperscript{2}Center for Manufacturing Research\\
Tennessee Technological University, Cookeville, TN, USA, \{tsakib42, asolanki42, shasan, nguo, srizvi\}@tntech.edu}}

\maketitle

\begin{abstract}
Autonomous vehicles rely on camera-based object detectors to find stop signs, and a printed adversarial patch can hide a sign from the detector for long enough that the vehicle does not stop. Defenses that remove the patch are too slow to run on every frame of an embedded computer, so recent work runs them only when a low-cost trigger suspects an attack. We show that a fixed trigger does not transfer reliably across object detectors. It raises false alarms in 93\% of clean runs with one detector and flags at most 5\% of patched runs with four others. We therefore propose \sys{}, a trigger calibrated using clean runs from the detector in use. \sys{} uses these runs to model normal detector behavior. At runtime, it accumulates missed detections and frame-to-frame changes in confidence to flag abnormal missed detections of the sign. It needs no attack data and no additional neural network, and it costs 23 microseconds per frame. On five object detectors in the CARLA simulator, \sys{} keeps the false alarms at or below 5\%. After calibration at three new signs, the \sys{} fallback reduces stop-line violations from 42\% to 25\%, while a simpler rule calibrated on the same clean runs leaves 40\%. On a small-scale vehicle (QCar2), the vehicle stopped at all 20 black- and white-patched signs in 10 runs with the fallback on, while all three black-patch runs with the fallback off failed. Our patches cover part of the sign or were optimized for another detector, and the thresholds must be fitted again for each detector, site and session.
\end{abstract}


\section{Introduction}
\label{sec:intro}

Autonomous vehicles use camera-based object detectors to find traffic signs, and they decide to brake based on these detections. However, such detectors can be fooled by physical adversarial attacks~\cite{solanki2025survey,eykholt2018physical,chen2018shapeshifter}. For example, a printed patch on a stop sign can cause the detector to miss the sign across a range of distances and viewing angles~\cite{zhao2019seeing}, and the harm is greatest just before the stop line, where the vehicle must decide to brake~\cite{wang2023sysadv}.

Several defenses locate or remove the patch in the image~\cite{naseer2019lgs,liu2022sac,lin2024nutnet}, but they are too slow to run on every frame of an embedded computer. For example, on a Jetson Orin Nano, local gradient smoothing (LGS)~\cite{naseer2019lgs} lowers the frame rate from 74 to 14 frames per second. Hence, recent work runs the heavy defense only on demand~\cite{wu2026adrod,mu2025adav,xu2025hyper3def}. This requires a \emph{trigger}, a low-cost rule that watches the detector output and raises a flag when it suspects an attack. The flag then starts the defense or a fallback stop.

However, existing triggers are either fixed rules or models trained on attacked examples. For example, AdROD-II~\cite{wu2026adrod} starts its defense when a tracked object is suddenly missed for three consecutive frames. This assumes that an attack causes consecutive missed detections and that such misses are rare during clean driving. Our experiments show that neither assumption holds across detectors. 

\begin{figure}[t]
\centering
\includegraphics[width=0.95\columnwidth]{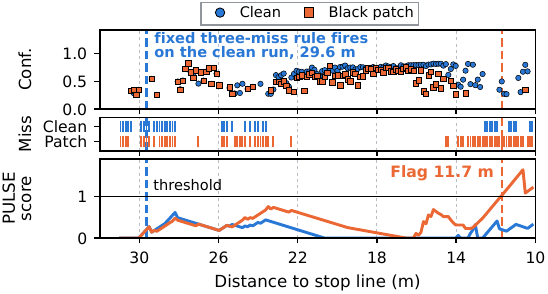}
\caption{A fixed rule raises a false alarm on a clean run, whereas \sys{} flags only the patched run. One CARLA~\cite{dosovitskiy2017carla} simulator run is shown without a patch (blue) and with the black patch (orange), with the detector confidence (top), the missed frames (middle) and the \sys{} score (bottom). The fixed three-miss rule fires on the clean run 29.6\,m before the stop line, and the \sys{} score crosses its threshold only in the patched run, at 11.7\,m.}
\label{fig:teaser}
\end{figure}

We tested this trigger in the CARLA driving simulator~\cite{dosovitskiy2017carla} with five object detectors. With a YOLOv8s trained on signs from the German Traffic Sign Recognition Benchmark (the \emph{GTSRB detector}), the trigger frequently raises false alarms on clean runs because the detector sometimes misses a clean sign for several consecutive frames (Fig.~\ref{fig:teaser}). With four detectors trained on Common Objects in Context (COCO), the trigger rarely fires, even on patched runs, because the patches rarely produce the consecutive misses that the rule expects. \emph{Thus, the same fixed trigger does not transfer reliably across detectors.}

To address this limitation, we propose \sys{} (patch-attack flagging using lightweight sequential evidence), a trigger that is fitted to the detector in use. \sys{} first learns from clean runs how the detector normally behaves, and then checks at every frame whether the detector output for the stop sign still looks like this clean behavior. It adds up two kinds of evidence over time, missed frames and jumps in the confidence~\cite{page1954cusum}, and it raises a flag when the evidence exceeds what any clean run has shown. The following are the major contributions of this paper.
\begin{itemize}
\item We demonstrate that the same patch affects five object detectors in different ways, and hence that a fixed trigger does not carry over from one detector to another.
\item We propose \sys{}, a novel trigger that reads only the detector output and needs no attack data and no additional neural network. It costs 23\us{} per frame and keeps the false alarms at or below 5\% on all five detectors on the design set.
\item We pair \sys{} with a fallback stop. At three new signs in CARLA, it lowers the runs that cross the stop line from 42\% to 25\%, and on a small-scale vehicle (QCar2) the vehicle stopped at all 20 black- and white-patched signs.
\end{itemize}

\section{Related Work}
\label{sec:related}

\textbf{Patch attacks and defenses.} Printed patches and altered signs can make an object detector miss a stop sign or give it a wrong label~\cite{eykholt2018physical,chen2018shapeshifter,zhao2019seeing}. A naturalistic adversarial patch (NAP) hides the attack in a pattern that looks natural to a person~\cite{hu2021naturalistic,durso2026nap}. Defenses locate and remove the patch in the image~\cite{naseer2019lgs,liu2022sac,lin2024nutnet} or certify the detector against patches up to a given size~\cite{xiang2021detectorguard}. However, both add computation to every frame.

\textbf{On-demand defenses and runtime monitors.} To reduce this cost, recent work runs the heavy defense only when a trigger fires, namely when a tracked object disappears abruptly~\cite{wu2026adrod}, when the detections disagree with an earlier frame~\cite{mu2025adav}, or when an attack detector fires~\cite{xu2025hyper3def,park2025ares}. Runtime monitors check the detections against the optical flow~\cite{xiao2019advit}, classify the path of a box over time~\cite{man2023percepguard}, compare the predicted and the observed motion of the vehicle~\cite{han2024visionguard}, or assert that detections do not flicker~\cite{kang2020assertions}. However, none of them is fitted to the clean behavior of the detector in use.

\textbf{Sequential tests.} A cumulative-sum (CUSUM) test adds up small deviations over time, and it has been used to detect sensor attacks~\cite{quinonez2020savior}. In target tracking, sequential tests confirm and delete tracks with range-dependent detection probabilities that come from a sensor model~\cite{blackman1999design}. \emph{In contrast, \sys{} measures the detector in use on clean runs at each range, takes its thresholds from these runs, and adds a test on the confidence for patches that do not remove the detection.}

\section{Problem Statement}
\label{sec:problem}

\textbf{Attacker.} The attacker attaches a printed patch to a stop sign, so that the object detector misses the sign long enough for the vehicle to cross the stop line without stopping. As in prior studies~\cite{eykholt2018physical,wang2023sysadv,wu2026adrod}, the attacker knows the detector but cannot access the software or the sensors of the vehicle. Our experiments cover a weaker attacker. We use patches that cover part of the sign and one NAP that was optimized for another detector.

\textbf{Defender.} The defender adds a \emph{trigger} to the vehicle, that is, a rule that reads the detector output at every frame and raises a \emph{flag} when it suspects an attack. The trigger sees only whether the detector found the sign, with what confidence, the depth at the detected box and the vehicle speed. For its setup, the defender has logs of clean runs from the same vehicle and no example of an attack. A \emph{run} is one pass of the vehicle toward a stop sign, from the first detection of the sign to the point where the vehicle has to stop. A run is \emph{clean} when the sign carries no patch and \emph{patched} otherwise.

\textbf{Problem.} At every frame of a run, the trigger must decide whether the missed detections are caused by a patch. We use three metrics. The \emph{false-alarm rate} is the share of clean runs that are flagged. The \emph{detection rate} is the share of patched runs that are flagged. The \emph{flag distance} is the distance remaining to the stop line when the flag is raised. A patch that hides the sign from the first frame is out of scope, as the trigger needs at least one detection.

\begin{figure}[t]
\centering
\includegraphics[width=0.74\columnwidth]{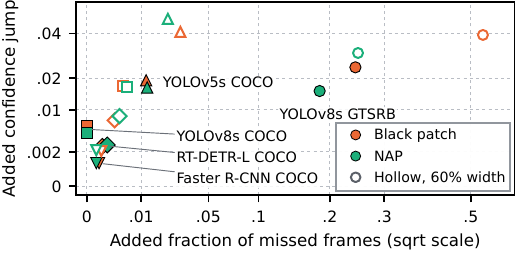}
\caption{Effect of the black patch (orange) and the NAP (green) on five detectors in the 40 CARLA runs, as the rise in the share of missed frames and in the confidence jump against the clean copy of the same run. Filled markers are patches at 42\% of the sign's width and hollow markers at 60\%.}
\label{fig:symptoms}
\end{figure}

\textbf{Research challenges.} A fixed rule, such as a flag after the sign is missing for three frames~\cite{wu2026adrod}, cannot meet these goals, which gives rise to the following challenges.

\emph{(C1) How to flag a patch whose effect changes with the detector?} Fig.~\ref{fig:symptoms} shows that the same patch harms each detector in a different way. With the GTSRB detector, the two patches at 42\% of the sign's width raise the share of missed frames by 24 and 18 percentage points. With the four COCO detectors, they raise it by 1.2 points at most. These detectors keep finding the sign, but their confidence becomes unsteady. We call the change in confidence between two detections in a row the \emph{confidence jump}. Hence, a rule that only counts missed frames sees the patch on one detector and not on the others.

\emph{(C2) How to tell a patch from the misses of a clean detector?} The GTSRB detector misses a clean sign in 21\% of the frames, and in 41\% of the frames between 10 and 14\,m, where the sign nears the edge of the camera frame. As a result, a fixed three-miss rule fires on 93\% (37 of 40) of the clean runs in CARLA (Fig.~\ref{fig:teaser}) and at 50 of 51 clean signs on our vehicle (\S\ref{sec:phys}).

\emph{(C3) How to set the thresholds without attack data and at a low cost?} The defender does not know which patch the attacker will use, so the thresholds must come from clean runs of the vehicle itself. The trigger also runs at every frame, so it must cost far less than the detector.

\section{Design of \sys{}}
\label{sec:design}

\begin{figure}[t]
\centering
\includegraphics[width=0.82\columnwidth]{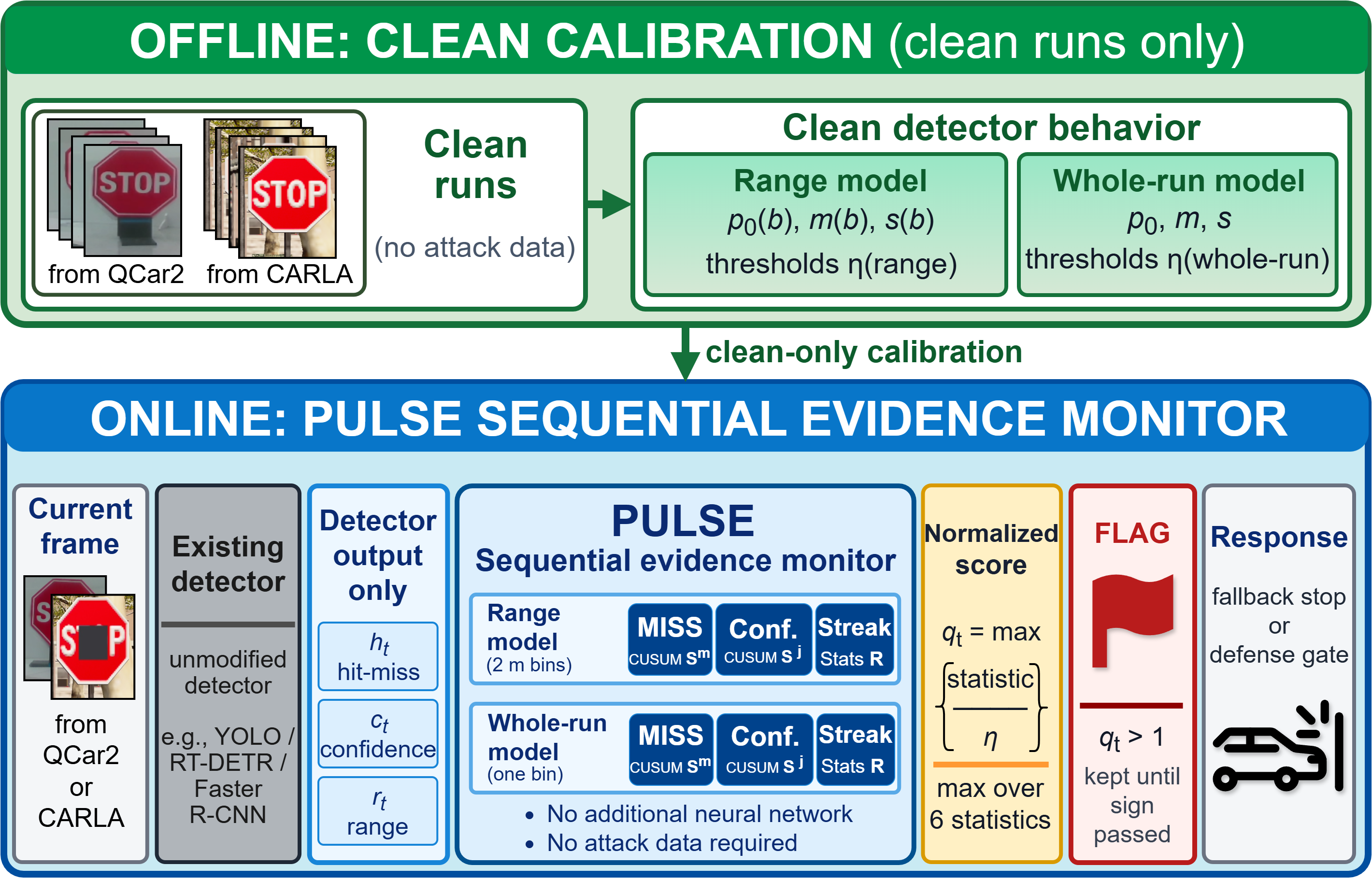}
\caption{Overview of \sys{}. Offline, \sys{} learns the clean detector behavior using a range model with distance bins and a whole-run model for the entire run. Online, it updates three statistics in each model and raises a flag when the largest normalized score exceeds 1.}
\label{fig:pulse_method}
\end{figure}

\sys{} works in two phases (Fig.~\ref{fig:pulse_method}). Offline, it learns from clean runs how the object detector normally behaves, and it sets its thresholds. Online, it reads the detector output at every frame and raises a flag when this output no longer looks like the clean behavior. Its design requires the following four steps, where Steps 1 to 3 answer the challenges C2, C1 and C3.

\begin{algorithm}[t]
\caption{\sys{} update at frame $t$ in one model}
\label{alg:pulse}
\begin{algorithmic}[1]
\footnotesize
\Require hit $h_t$, confidence $c_t$, range bin $b$, clean model $p_0$, $m$, $s$
\State $p_1\gets\min\{0.95,\ p_0(b)+\Delta\}$
\If{$h_t=0$} \Comment{the sign is missed}
\State $S^m\gets\max\big(0,\ S^m+\log\frac{p_1}{p_0(b)}\big)$
\State $R\gets R-\log p_0(b)$ \Comment{once three detections were seen}
\Else \Comment{the sign is detected}
\State $S^m\gets\max\big(0,\ S^m+\log\frac{1-p_1}{1-p_0(b)}\big)$, \quad $R\gets 0$
\State $S^j\gets\max\big(0,\ S^j+\frac{|c_t-c_{t'}|-m(b)}{s(b)}-\kappa\big)$
\EndIf
\State $q_t\gets$ largest of $S^m/\eta^m$, $S^j/\eta^j$ and $R/\eta^R$ over both models
\If{$q_t>1$} raise the flag and keep it until the sign is passed \EndIf
\end{algorithmic}
\end{algorithm}

\textbf{Step 1: Learning the clean behavior.} At frame $t$, \sys{} reads three values for the monitored sign. The hit $h_t$ is 1 when the detector finds the sign and 0 when it misses it. The confidence $c_t$ is the detector's score for the sign. The range $r_t$ is the distance to the sign, which is measured when the sign is detected and estimated from the last measurement and the vehicle speed otherwise. \sys{} groups the ranges into bins, and $b$ is the bin of $r_t$. From the clean runs, \sys{} learns two things for each bin. The first is the miss rate $p_0(b)$, the share of frames in which the clean detector misses the sign, smoothed as (misses $+\,0.5$)/(frames $+\,1$). The second is the usual size of the confidence jump, stored as its median $m(b)$ and its interquartile range $s(b)$. \sys{} uses two models. The \emph{range model} uses bins of 2\,m, and the \emph{whole-run model} uses one bin for the whole run. The range model accounts for the higher number of clean misses near the stop line (C2), which reduces false alarms there. However, this can make it less sensitive to a patch that acts near the stop line. The whole-run model helps cover this case.

\textbf{Step 2: Updating three statistics.} In each model, \sys{} updates three statistics at every frame (Algorithm~\ref{alg:pulse}). Each one is a running sum that grows when the detector output is unusual and falls back when it is normal.

\emph{Miss CUSUM $S^m$.} This statistic adds up missed frames, even when they are scattered. It has the form of Page's CUSUM test~\cite{page1954cusum}. Each miss adds $\alpha=\log(p_1/p_0)$ and each detection subtracts $\beta=\log\frac{1-p_0}{1-p_1}$, where $p_1=\min\{0.95,\,p_0(b)+\Delta\}$ is the miss rate that we treat as an attack. Hence, $S^m$ grows once the miss rate exceeds $\rho^*=\beta/(\alpha+\beta)$, no matter how the misses are spaced. For example, at 14 to 20\,m the clean GTSRB detector misses 3 to 4\% of the frames, and $S^m$ grows once it misses more than 12 to 13\%.

\emph{Confidence CUSUM $S^j$.} This statistic answers C1. At each detection it adds the confidence jump since the previous detected frame $t'$, measured against the clean median $m(b)$ and spread $s(b)$, and subtracts a slack $\kappa$ that absorbs ordinary jumps.

\emph{Streak statistic $R$.} After three detections, this statistic adds $-\log p_0(b)$ at every miss and resets to zero at every detection. Hence, it reacts quickly to a row of misses where the clean detector rarely misses. In the whole-run model, $R$ is proportional to the length of the current miss streak. Therefore, the calibrated miss streak, our strongest baseline, is a special case of \sys{} with this statistic alone.

\textbf{Step 3: Setting the thresholds from clean runs.} Each of the six statistics (three per model) has its own threshold \mbox{$\eta=\max\{1,\ 1.1\,\hat{S}+0.5\}$}, where $\hat{S}$ is the largest value that the statistic reaches in any clean run. In other words, the threshold sits just above the worst clean case, with a safety \emph{margin} of 1.1. With $n$ clean runs, a new clean run of the same kind exceeds one of the six thresholds with a probability of at most $6/(n+1)$~\cite{vovk2005algorithmic}. This bound is only approximate, so we also measure the false alarms directly by leaving each run out in turn. The design choices (two models, three statistics, $\Delta=0.25$, $\kappa=2$ and the margin) were made once on the design set and were then kept fixed for all held-out sets and detectors. \sys{} is not sensitive to them, as margins of 1.0 to 1.25, $\Delta$ of 0.1 to 0.5 and $\kappa$ of 1 to 3 give 1 to 3 false alarms and 32 to 39 black-patch flags in 40 runs.

\begin{table}[t]
\centering
\caption{Effect of each part of \sys{} on the design set with the GTSRB detector, as runs flagged out of 40.}
\label{tab:ablation}
\footnotesize
\setlength{\tabcolsep}{5pt}
\begin{tabular}{lccc}
\toprule
Variant & Clean & Black & NAP \\
\midrule
\sys{}, two models, three statistics & 1 & 38 & 31 \\
Range model only & 1 & 24 & 13 \\
Whole-run model only & 1 & 38 & 29 \\
Without the streak statistic & 1 & 30 & 20 \\
Without the miss CUSUM & 1 & 35 & 26 \\
Without the confidence CUSUM & 1 & 38 & 29 \\
\bottomrule
\end{tabular}
\end{table}

\textbf{Each part contributes.} Table~\ref{tab:ablation} removes one part of \sys{} at a time. With the GTSRB detector, the streak statistic contributes the most and the confidence CUSUM the least, but the latter produces every flag on the COCO YOLOv8s. The whole-run model alone gives all but 2 flags, but at new signs the miss CUSUM of the range model produces 8 of the 10 stops that \sys{} adds (\S\ref{sec:eval-safety}).

\textbf{Step 4: Raising the flag and responding.} The \emph{score} $q_t$ is the largest of the six statistics, each divided by its threshold. \sys{} raises the flag when $q_t>1$ and keeps it until the vehicle has passed the sign. A flag can start one of two responses.

With a \emph{fallback stop}, the flag backs up the planner. A simple planner brakes only after it confirms the sign, for example after three detections in a row within a set distance of the sign. A patch that hides the sign inside this distance prevents the stop. With the fallback, a flag also makes the planner stop at the sign. At a real stop sign, a false alarm only makes a required stop come earlier. However, a spurious sign detection followed by missed detections could cause an unnecessary stop unless a map of the signs rules it out.

With a \emph{defense gate}, a flag instead starts a patch-removal defense such as LGS, and a false alarm costs only computation.

\section{Implementation and Evaluation}
\label{sec:eval}

We ask whether a fixed trigger works when the object detector changes (\S\ref{sec:eval-transfer}), whether \sys{} still works on conditions that it was not designed on (\S\ref{sec:eval-robust}) and whether a flag prevents the vehicle from crossing the stop line (\S\ref{sec:eval-safety}). We then measure its cost (\S\ref{sec:eval-edge}) and test it on a physical vehicle (\S\ref{sec:phys}).

\subsection{Experimental Setup}
\label{sec:eval-method}

\begin{figure}[t]
\centering
\includegraphics[width=0.86\columnwidth]{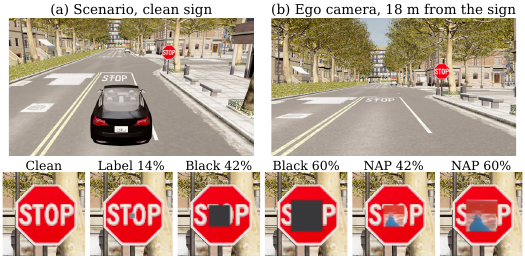}
\caption{The CARLA scenario. (a) The vehicle and the clean stop sign. (b) A camera frame 18\,m from the sign. Bottom, the sign at 12\,m when clean, with the harmless label, and with the black patch and the NAP at 42\% and 60\% of its width.}
\label{fig:carla}
\end{figure}

\textbf{Simulator.} CARLA~\cite{dosovitskiy2017carla} is an open-source driving simulator that renders the camera images of a vehicle and simulates its motion in a virtual town. We rebuilt the stop-sign scenario of our vehicle testbed in CARLA 0.9.15 on its Town10HD map. The vehicle drives straight toward a stop sign for 32\,m, and its camera records at 1280 by 720 pixels and 30 frames per second. We recorded 40 clean runs that differ in daytime weather, sun position, lane offset and speed (14 to 25\,km/h). To attack a run, we paste a patch onto the sign in every frame of that run (Fig.~\ref{fig:carla}), so each patched run has a clean copy that differs only in the patch. We use two patches, each 42\% of the sign's width. The \emph{black patch} is a dark rectangle that covers the word STOP. The \emph{NAP} is an image of the printed NAP of our testbed, cropped from camera frames. It comes from the work of D'Urso et al., who optimized such patches against a YOLOv5 trained on CompGTSRB~\cite{durso2026nap}. The \emph{design set} consists of the 40 clean runs and their two patched versions. The distance to the sign is read from the simulator's depth image at the detected box, never from the sign's true position. Monitoring ends 10\,m before the sign, where the sign starts to leave the camera frame.

\textbf{Detectors.} The \emph{GTSRB detector} is the YOLOv8s model of our physical testbed, fine-tuned on CompGTSRB~\cite{durso2026nap}, which contains signs of the 43 GTSRB classes~\cite{stallkamp2012gtsrb} on testbed backgrounds. The other four detectors are trained on COCO. They are a YOLOv8s~\cite{ultralytics2023yolov8}, the YOLOv5s~\cite{jocher2020yolov5} that AdROD is built on, RT-DETR-L~\cite{zhao2024rtdetr} and Faster R-CNN~\cite{ren2015faster}. All use a confidence threshold of 0.25.

\textbf{Baselines.} We compare \sys{} with four rules that read the same detector output. (a) The \emph{disappearance trigger} follows AdROD-II. It tracks the box with a Kalman filter and fires when the sign is abruptly missing for three frames. No code is publicly available for AdROD, so we implemented it from the description in the paper. (b) The \emph{three-miss rule} fires on three missed frames in a row after three detections. (c) The \emph{calibrated miss streak} fires when the current row of missed frames is longer than the longest row in any clean run. (d) The \emph{calibrated window rule}~\cite{blackman1999design} fires when the misses in the last 0.5\,s exceed the most seen in a clean run. Rules (a) and (b) are fixed, whereas (c) and (d) are fitted on clean runs like \sys{}.

\textbf{Protocol.} Each run is tested with thresholds fitted on the other 39 clean runs. A sign that is never detected counts as not flagged. After we fixed the design, we tested it without any change on four held-out sets. These are (i) patches at 25\% and 60\% of the sign's width, (ii) 39 faster runs at 32, 40 and 47\,km/h, (iii) 60 runs at three other signs in Town05, recorded as two samples of 30, and (iv) 40 runs at night, in dense fog, in heavy rain and at dusk. A flag is in time for a \emph{comfortable stop} if the distance left covers a 0.5\,s reaction and braking at 3\,m/s$^2$, and for a \emph{hard stop} if the same holds at 6\,m/s$^2$.

\begin{figure}[t]
\centering
\begin{minipage}[c]{0.46\columnwidth}
\includegraphics[width=\linewidth]{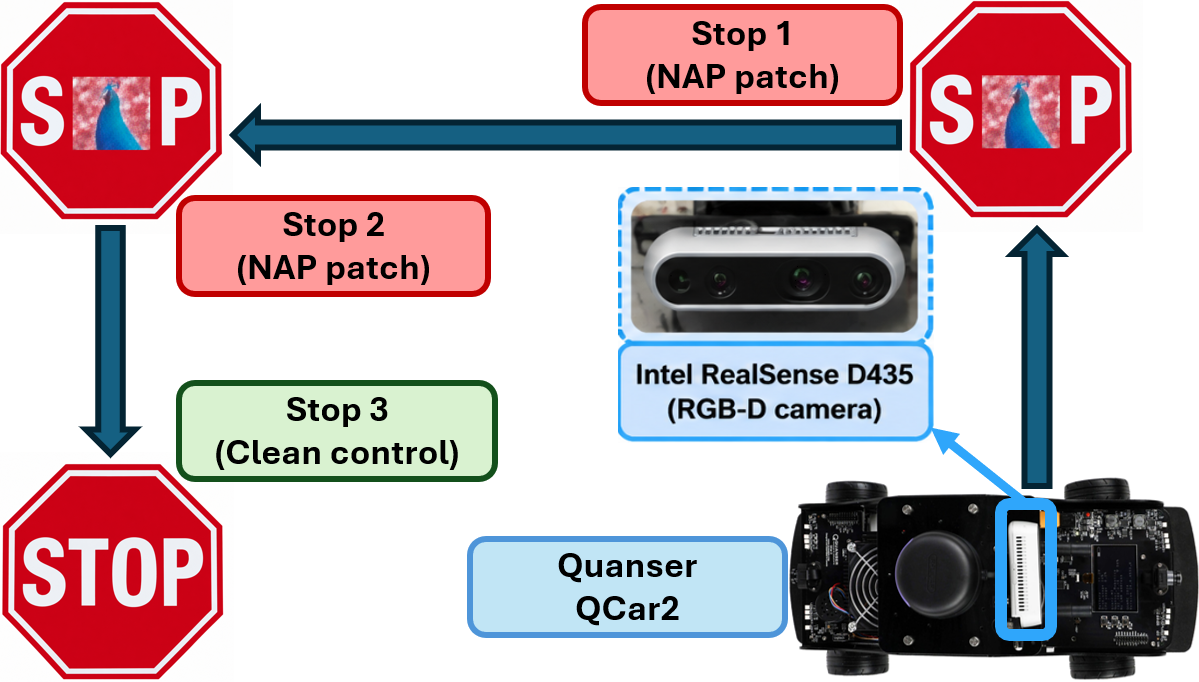}
\end{minipage}\hfill
\begin{minipage}[c]{0.47\columnwidth}
\centering
\setlength{\tabcolsep}{1.5pt}
\begin{tabular}{ccc}
\includegraphics[width=0.25\linewidth]{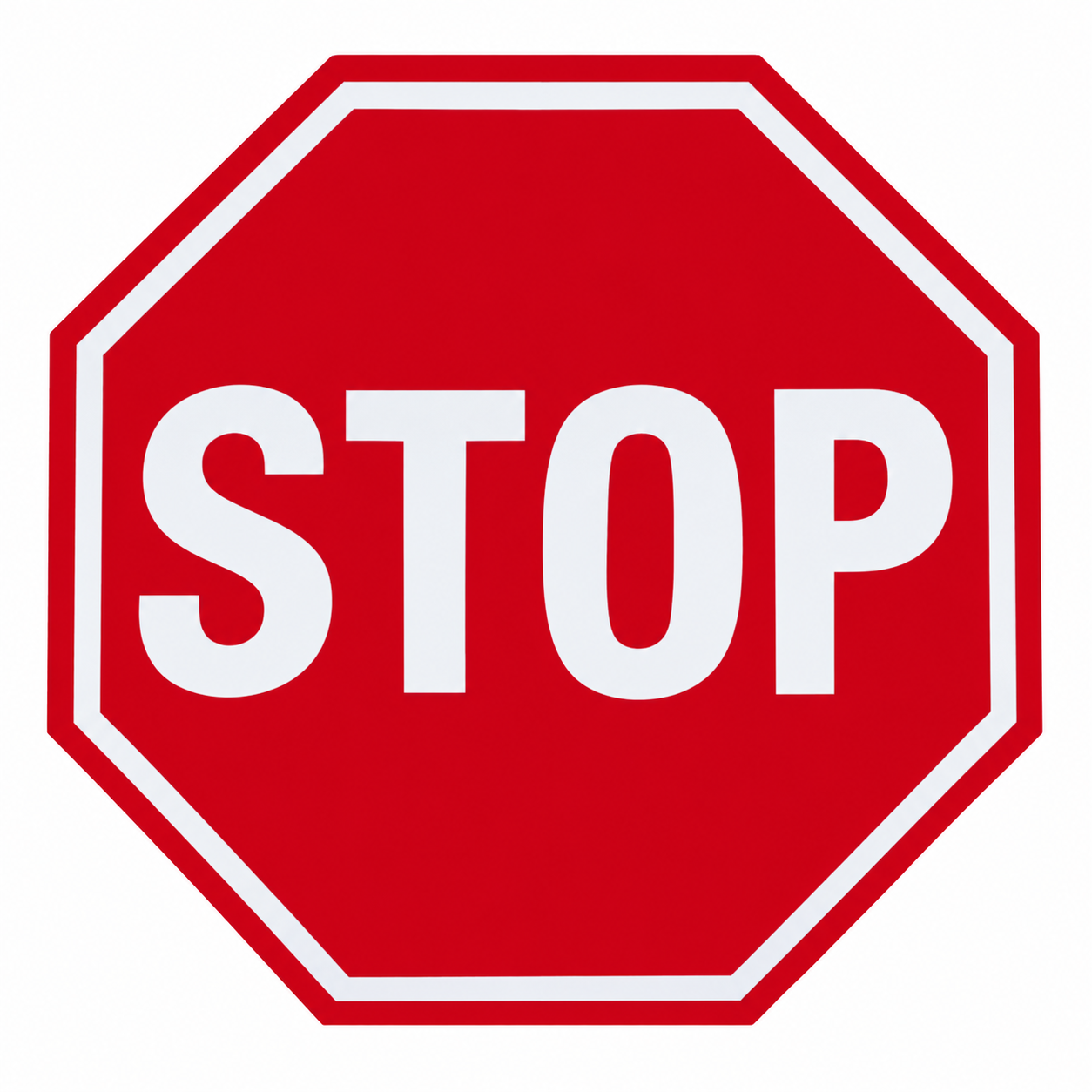} &
\includegraphics[width=0.25\linewidth]{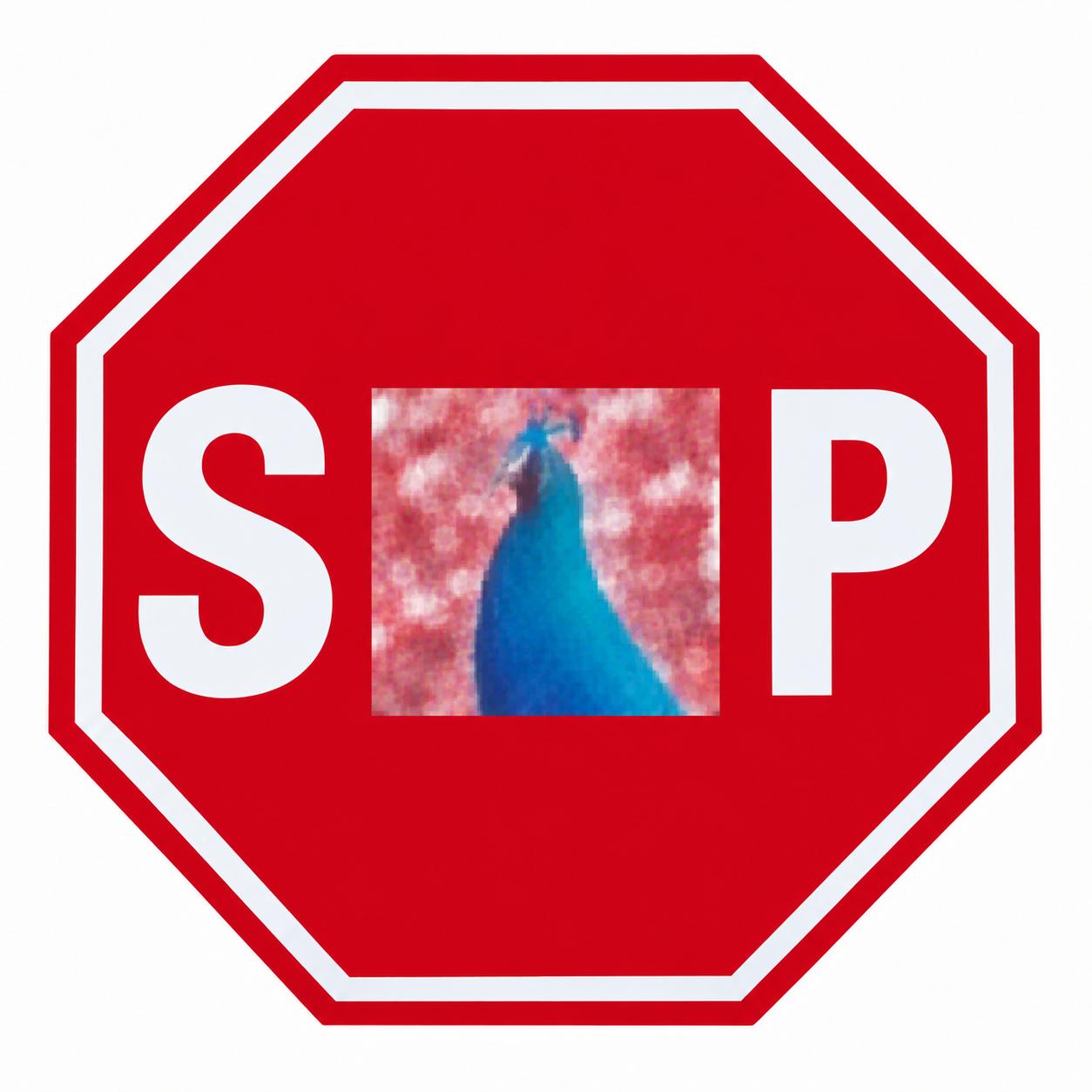} &
\includegraphics[width=0.25\linewidth]{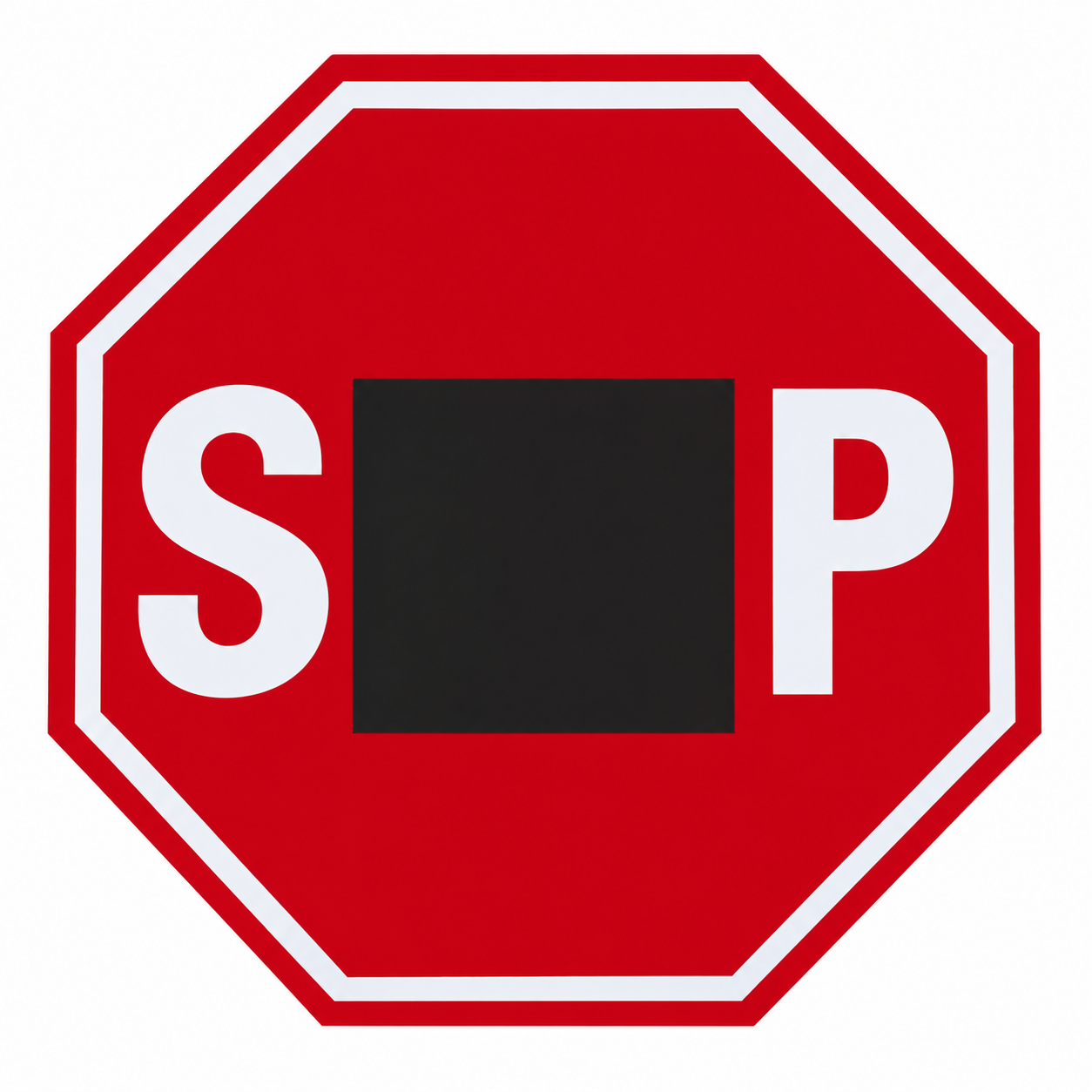} \\[-1mm]
{\scriptsize Clean} & {\scriptsize NAP} & {\scriptsize Black} \\
\includegraphics[width=0.25\linewidth]{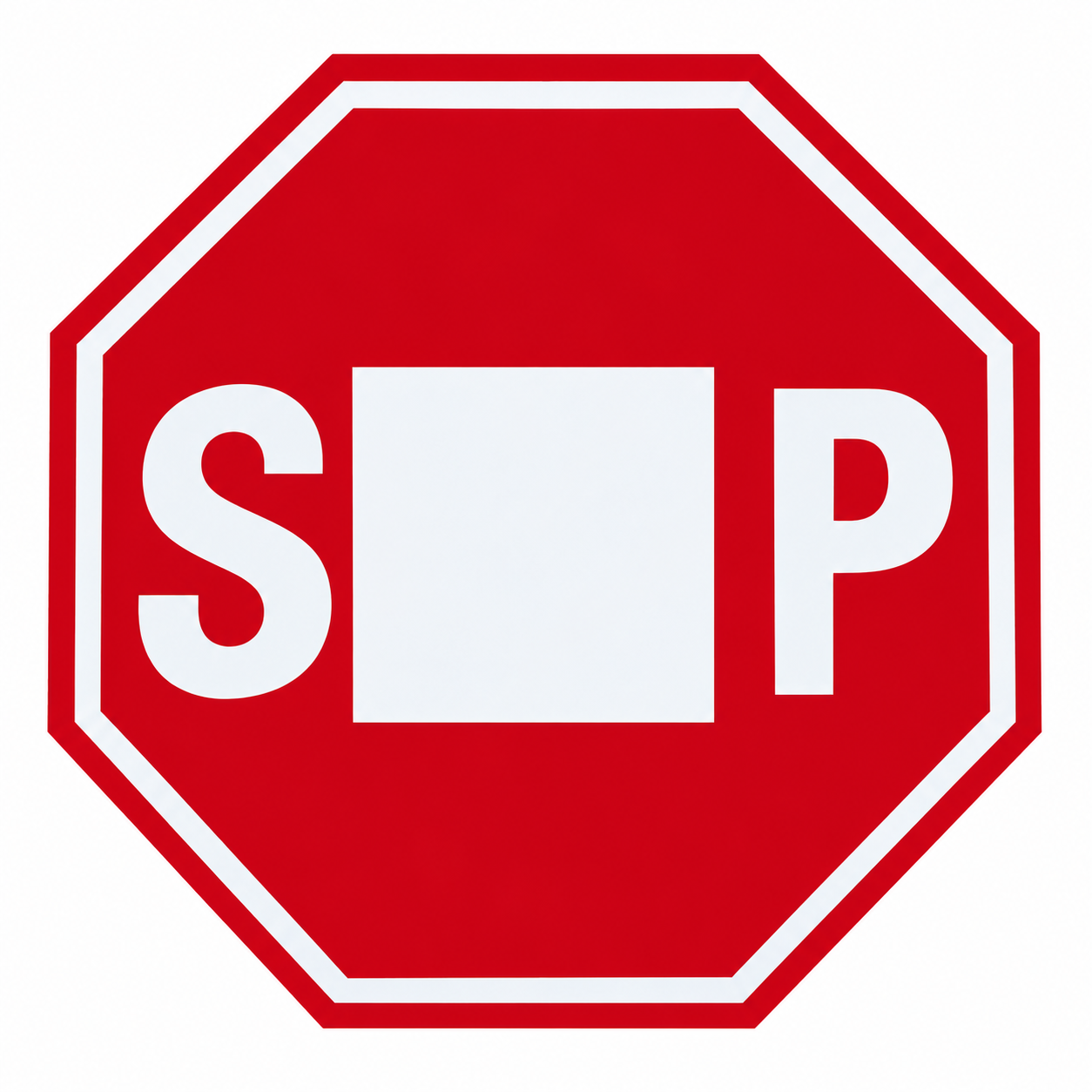} &
\includegraphics[width=0.25\linewidth]{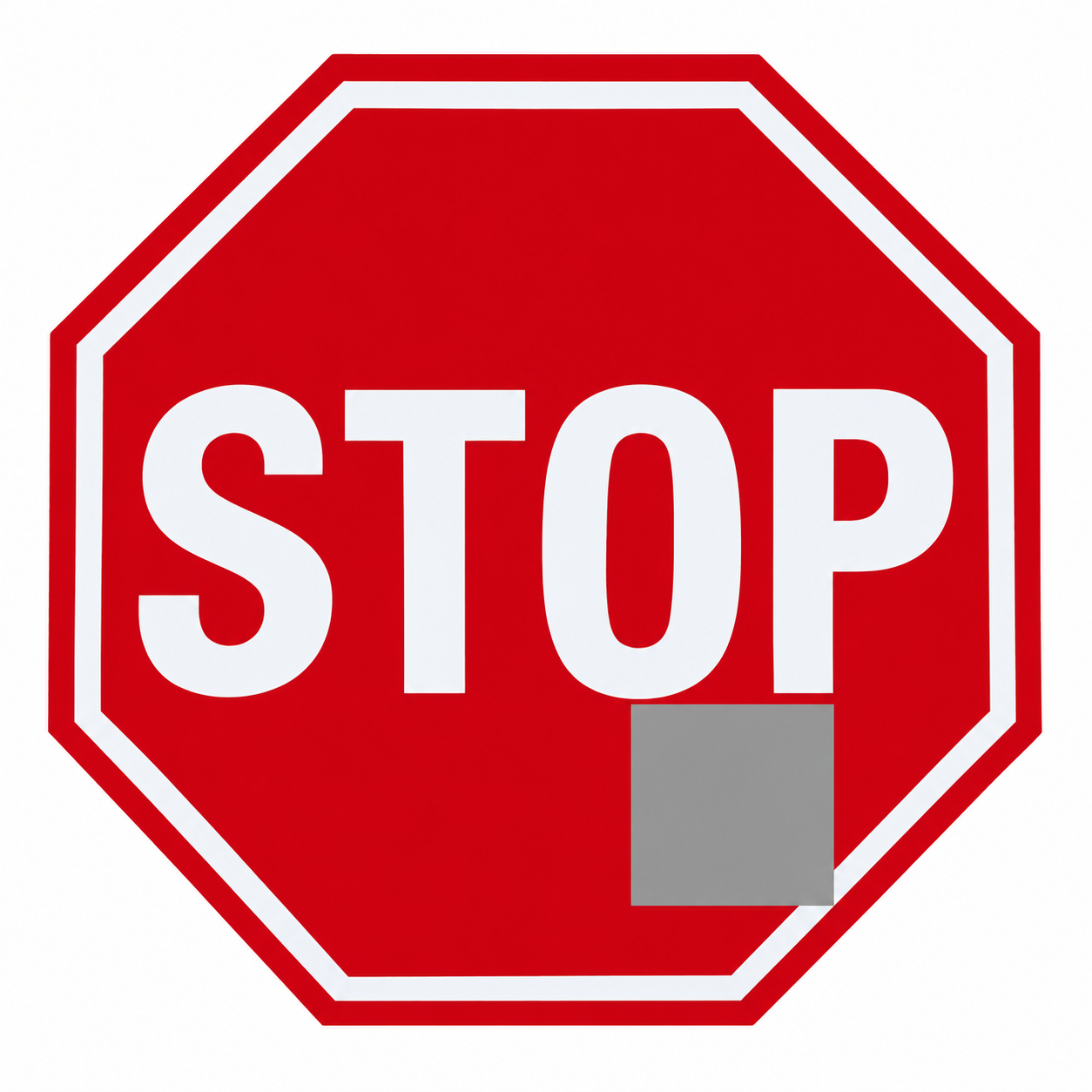} & \\[-1mm]
{\scriptsize White} & {\scriptsize Grey} &
\end{tabular}
\end{minipage}
\caption{The QCar2 testbed (left) and the sign conditions (right). Signs 1 and 2 carry the patch and sign 3 stays clean. The patches are 76\,mm squares, 37.5\% of the 203\,mm sign, and the grey sticker is a later harmless control.}
\label{fig:qcar2_testbed}
\end{figure}

\textbf{Vehicle testbed.} The Quanser QCar2 (Fig.~\ref{fig:qcar2_testbed}) is a research vehicle one tenth of the size of a car. Its onboard computer is an NVIDIA Jetson AGX Orin, and its Intel RealSense D435 camera gives a color image and a depth image. It follows a route with three stop signs~\cite{sakib2026vulnerability} and runs the GTSRB detector as a TensorRT FP32 engine at about 26 frames per second with a confidence threshold of 0.30. It closes on a sign at about 0.34\,m/s, as estimated from the depth image. The vehicle must stop 1.0\,m before each sign, which we call the \emph{stop point}. It brakes there after it detects the sign in three control cycles in a row. Otherwise a failsafe halts the vehicle, and we count the run as a \emph{failure}.

\textbf{Vehicle sessions.} One vehicle run passes three signs. Signs 1 and 2 carry the patch and sign 3 stays clean, so we count the vehicle results per sign. The first session has 30 runs in six blocks of five, in the order clean, NAP, clean, black, white, clean. Here the vehicle only logged the detector output, and we tested every rule offline on these logs. One day later we ran a closed-loop session, in which the range model of \sys{} ran on the vehicle with thresholds from the clean logs of the first session. When \sys{} raised a flag, the vehicle capped its throttle and stopped at the stop point. This session has five closed-loop runs each with no patch, the black patch, the white patch and the NAP, and three black-patch runs with the fallback off.

\subsection{Fixed Trigger and \sys{} Across Detectors}
\label{sec:eval-transfer}

\begin{table}[t]
\centering
\caption{Runs flagged out of 40 on the design set. Each cell reads clean\,/\,black patch\,/\,NAP, so a good rule has a low first number and high second and third numbers. The last column is for patches at 60\% of the sign's width (black patch\,/\,NAP). Trigger is the disappearance trigger that follows AdROD-II.}
\label{tab:carla}
\footnotesize
\setlength{\tabcolsep}{2.2pt}
\begin{tabular}{lccccc}
\toprule
Detector & \sys{} & Streak & Window & Trigger & \sys{}, 60\% \\
\midrule
YOLOv8s, GTSRB & 1/38/31 & 1/35/26 & 0/34/24 & 37/39/40 & 40/40 \\
YOLOv8s, COCO & 2/4/2 & 1/0/0 & 1/0/0 & 0/0/0 & 16/28 \\
YOLOv5s, COCO & 2/25/27 & 1/7/8 & 1/9/8 & 0/2/2 & 40/40 \\
RT-DETR-L, COCO & 0/6/6 & 0/2/3 & 0/3/4 & 0/0/0 & 16/26 \\
Faster R-CNN, COCO & 1/4/4 & 0/2/1 & 0/2/1 & 0/0/0 & 7/6 \\
\bottomrule
\end{tabular}
\end{table}

By analyzing the results in Table~\ref{tab:carla}, we made the following key observations.

\textbf{A fixed trigger is tied to its object detector.} With the GTSRB detector, the disappearance trigger fires on 93\% (37 of 40) of the clean runs. With the four COCO detectors the result is reversed. The trigger never fires on a clean run, but it also fires on at most 2 of 40 patched runs, as these detectors keep detecting the patched sign with an unsteady confidence. Hence, the same fixed rule fires too often on one detector and too rarely on the others.

\textbf{\sys{} keeps the false alarms low on every detector.} After \sys{} is fitted on the clean runs of each detector, it raises 0 to 2 false alarms in 40 runs (at most 5\%) on all five detectors. With the GTSRB detector, \sys{} flags 95\% of the black-patch runs and 78\% of the NAP runs, and the calibrated miss streak flags 88\% and 65\%. This difference is not significant (exact McNemar $p=0.375$ and $0.125$). With the YOLOv5s, \sys{} flags 63\% and 68\% of the patched runs, whereas the streak flags 18\% and 20\% ($p<10^{-5}$). The reason is that on this detector the patch mostly changes the confidence, which only \sys{} reads. The other three detectors are barely affected by the 42\% patches, so \sys{} flags 2 to 6 of 40 runs, and 6 to 28 when the patch grows to 60\%. With the GTSRB detector, the flags of \sys{} come a median 11.8\,m (black) and 11.0\,m (NAP) before the stop line, and 31 of 38 and 24 of 31 of them leave room for a comfortable stop.

\subsection{Results on Held-Out Conditions}
\label{sec:eval-robust}

\begin{table}[t]
\centering
\caption{Held-out sets with the design unchanged, as runs flagged by \sys{} and, in parentheses, by the calibrated miss streak, out of $n$. Rows marked $\dagger$ reuse the thresholds of the design set.}
\label{tab:heldout}
\footnotesize
\setlength{\tabcolsep}{1.5pt}
\begin{tabular}{lccccccc}
\toprule
& & \multicolumn{3}{c}{GTSRB YOLOv8s} & \multicolumn{3}{c}{COCO YOLOv8s} \\
\cmidrule(lr){3-5}\cmidrule(lr){6-8}
Held-out set & $n$ & Clean & Black & NAP & Clean & Black & NAP \\
\midrule
Patch at 25\% & 40 & 1 (1) & 5 (4) & 7 (5) & 2 (1) & 4 (1) & 4 (1) \\
Patch at 60\% & 40 & 1 (1) & 40 (40) & 40 (39) & 2 (1) & 16 (8) & 28 (8) \\
32 to 47\,km/h & 39 & 5 (1) & 33 (28) & 18 (17) & 2 (0) & 8 (0) & 6 (0) \\
32 to 47\,km/h$^\dagger$ & 39 & 0 (0) & 15 (16) & 6 (8) & 0 (0) & 5 (0) & 4 (0) \\
New signs$^\dagger$ & 60 & 21 (16) & 37 (32) & 36 (31) & 0 (0) & 18 (1) & 17 (0) \\
New signs & 60 & 4 (1) & 28 (7) & 13 (6) & 3 (0) & 40 (2) & 33 (0) \\
New signs, per sign & 60 & 14 (4) & 59 (34) & 51 (32) & 8 (0) & 47 (2) & 45 (0) \\
Weather, light$^\dagger$ & 40 & 9 (4) & 33 (31) & 27 (23) & 0 (0) & 5 (2) & 4 (1) \\
\bottomrule
\end{tabular}
\end{table}

\textbf{The flags follow the patch size.} Table~\ref{tab:heldout} reports the held-out sets. With the GTSRB detector, \sys{} flags 13\%, 95\% and 100\% of the black-patch runs when the patch covers 25\%, 42\% and 60\% of the sign's width, as a small patch does little harm to the detector.

\textbf{At higher speed \sys{} flags earlier, but less room is left.} At 32 to 47\,km/h, \sys{} flags 33 of 39 black-patch runs a median 15.1\,m before the stop line, and the streak flags 28 at 11.2\,m. \sys{} raises 5 false alarms here and the streak 1. Only 15 flags of \sys{} and 5 of the streak leave room for a hard stop, as the detector first finds the sign about 29\,m away.

\textbf{New signs need new thresholds.} The GTSRB detector finds the three Town05 signs in 75\%, 83\% and 34\% of the clean frames. With the thresholds from Town10, \sys{} raises false alarms in 35\% (21 of 60) of the clean runs. After it is fitted on the clean runs of Town05, the false alarms fall to 4 of 60. \sys{} then flags 47\% of the black-patch runs and 22\% of the NAP runs, whereas the streak flags 12\% and 10\%. The reason is that the streak has one threshold for all three signs, and the sign that the detector finds least sets it high.

\textbf{Weather and light.} At night, in fog, in rain and at dusk, the thresholds of the design set flag 33 black-patch and 27 NAP runs of 40, but they raise 9 false alarms. A harmless label that covers 14\% of the sign's width leaves 1 or 2 false alarms in 40.

\begin{figure}[t]
\centering
\includegraphics[width=0.9\columnwidth]{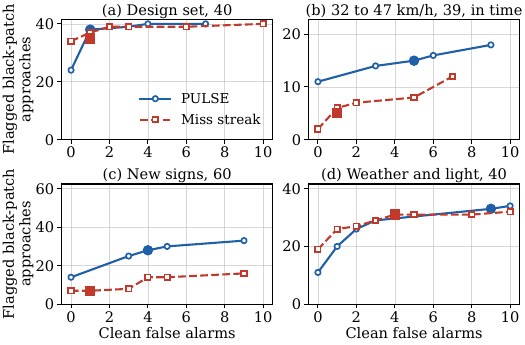}
\caption{\sys{} and the calibrated miss streak at the same number of clean false alarms, with the GTSRB detector and the black patch. Filled markers are the results of Tables~\ref{tab:carla} and~\ref{tab:heldout}. Panel (b) counts only the flags in time for a hard stop.}
\label{fig:opcurves}
\end{figure}

\textbf{Comparison at equal false alarms.} Fig.~\ref{fig:opcurves} compares \sys{} and the streak at the same number of false alarms. On the design set the two rules agree from 1 false alarm on, and in new weather and light the streak is slightly ahead. At new signs \sys{} flags about twice as many runs at every count, and at 32 to 47\,km/h it gives 11 flags in time for a hard stop at no false alarm, against 2. In summary, \sys{} does not replace a calibrated streak at a calibrated site where the patch hides the sign for many frames in a row. Its gain is at new signs, in earlier flags, and on detectors that keep detecting the patched sign.

\subsection{Closed-Loop Safety Evaluation}
\label{sec:eval-safety}

\begin{table}[t]
\centering
\caption{Closed-loop CARLA runs with the GTSRB detector and the 60\% black patch. For Town05, two numbers give the result with thresholds pooled over the signs\,/\,fitted per sign.}
\label{tab:loop}
\footnotesize
\setlength{\tabcolsep}{2.6pt}
\begin{tabular}{lcccc}
\toprule
& \multicolumn{2}{c}{Design set, 40 runs} & \multicolumn{2}{c}{Town05, 60 runs} \\
\cmidrule(lr){2-3}\cmidrule(lr){4-5}
Stop policy & Violations & Take-overs & Violations & Take-overs \\
\midrule
Gated planner alone & 13 & n/a & 25 & n/a \\
Latching, no gate & 0 & n/a & 23 & n/a \\
Three-miss fallback & 0 & 24 & 20 & 32 \\
Streak fallback & 0 & 1 & 24\,/\,20 & 1\,/\,2 \\
\sys{} fallback & 0 & 0 & 15\,/\,13 & 1\,/\,9 \\
\bottomrule
\end{tabular}
\end{table}

In this experiment the flag controls the vehicle. We drove the 40 design configurations and the 60 Town05 configurations again in CARLA as closed-loop runs, once per configuration and stop policy (Table~\ref{tab:loop}). The \emph{gated planner} decides to stop after three detections in a row within 20\,m of the sign, and then brakes to the stop line with at most 3.4\,m/s$^2$~\cite{aashto2018green}. A \emph{latching planner} drops this gate. The other three policies add a fallback to the gated planner, so that a flag from the three-miss rule, the streak or \sys{} also makes it stop. A \emph{violation} is a patched run in which the vehicle crosses the stop line. A \emph{take-over} is a clean run in which the fallback stops the vehicle before the planner decides to. We use the 60\% black patch, which often defeats the gated planner.

\textbf{On the design set every fallback works.} The gated planner alone crosses the stop line in 33\% (13 of 40) of the patched runs, and each of the other policies removes all 13 violations (exact McNemar $p<0.001$). However, the three-miss rule also takes over in 60\% (24 of 40) of the clean runs, so it replaces the planner that it should only back up. The streak takes over in 1 clean run and \sys{} in none.

\textbf{At new signs \sys{} leaves the fewest violations.} Here every policy is fitted on clean Town05 runs. The gated planner alone crosses the stop line in 42\% (25 of 60) of the patched runs. In 12 of them the sign is never detected, which no trigger of this kind can flag. With the \sys{} fallback the violations fall to 25\% (15 of 60), whereas the streak fallback leaves 40\% (24 of 60), each at 1 take-over. We added the second sample of 30 after the first gave $p=0.06$, and the difference is significant after adjusting for the two looks ($p=0.008$). No clean run crossed the stop line.

\textbf{The gain comes from scattered misses.} In 13 of the 25 violations the sign was detected at some point. Of these 13, \sys{} removes 9, the three-miss rule 5 and the streak 2. As each policy drives its own run, \sys{} also stopped at one of the other 12 signs and the streak added one violation. The reason is that at these signs the detector misses single frames here and there, which \sys{} adds up, whereas the streak waits for one long row.

\subsection{Overhead on Edge Platforms}
\label{sec:eval-edge}

\begin{table}[t]
\centering
\caption{QCar2 sessions, counted per sign. Rows give the runs in which the vehicle failed to stop at sign 1, or the signs flagged. The last column is the median distance from sign 1 at the flag, for the black and white patches.}
\label{tab:qcar}
\footnotesize
\setlength{\tabcolsep}{3.2pt}
\begin{tabular}{lccccc}
\toprule
& Clean & NAP & Black & White & Flag at \\
\midrule
\multicolumn{6}{l}{\textit{First session, log only, tested offline}} \\
Vehicle failed at sign 1 & 0/15 & 0/5 & 4/5 & 5/5 & \\
\sys{}, two models & 2/51 & 3/10 & 5/6 & 5/5 & 3.1\,m \\
Miss streak, calibrated & 1/51 & 1/10 & 4/6 & 5/5 & 1.5\,m \\
\midrule
\multicolumn{6}{l}{\textit{Closed-loop session, fallback on}} \\
Vehicle failed at sign 1 & 0/5 & 0/5 & 0/5 & 0/5 & \\
Failed with the fallback off & & & 3/3 & & \\
\sys{}, range model & 6/30 & 3/10 & 8/10 & 10/10 & 2.3\,m \\
\bottomrule
\end{tabular}
\end{table}

One update of \sys{} takes 22.9\us{} (median) and 27.2\us{} (99th percentile) in Python on a Jetson Orin Nano at 15\,W. On the QCar2, the update with logging takes 97\us{}, which is 0.35\% of the 27.5\,ms detector call. To measure the effect on the frame rate, we replayed 10 design runs and their black-patch copies on the Orin Nano, with the GTSRB detector as a TensorRT FP16 engine and LGS as the defense. The loop runs at 74 frames per second with or without \sys{}, and at 14 when LGS runs on every frame. With \sys{} as the trigger, LGS runs on none of the clean frames and on 3 to 4\% of the patched frames. However, LGS brings back few detections after the flag, as the share of frames with a detection rises only from 11\% to 13\% (black) and from 12\% to 20\% (NAP). Therefore, the fallback stop is the more useful response against these patches.

\subsection{Physical Proof of Concept on the QCar2}
\label{sec:phys}

\textbf{Plain patches defeat the detector on the vehicle.} Table~\ref{tab:qcar} reports both vehicle sessions. In the first session the detector finds the clean sign 1 in 90\% of the frames. The black and white patches lower this to 44\% and 25\%, and the vehicle fails to stop at sign 1 in 4 and 5 of 5 runs. The NAP lowers it to 81\% and causes no failure.

\textbf{\sys{} flags earlier than the miss streak.} On the logs of the first session, \sys{} flags sign 1 in all 10 black- and white-patch runs. Its flags come a median 3.1\,m from the sign, and those of the streak 1.5\,m. In the 9 failed runs, the flag of \sys{} comes a median 5.5\,s before the stop point and that of the streak 1.4\,s (sign test $p=0.004$). \sys{} raises 2 false alarms at 51 clean signs and the streak 1.

\textbf{The fallback stops the patched runs.} The closed-loop session has five runs per condition, so it is a proof of concept and not a statistical validation. With the fallback on, the vehicle stopped at all 20 black- and white-patched signs of the 10 runs, which gives a 95\% confidence interval of 0 to 31\% for the failure probability per run. \sys{} flagged 18 of the 20 signs, and the other 2 stops came from the vehicle's own stop logic. In the three black-patch runs with the fallback off, \sys{} raised a flag every time but the vehicle never stopped at sign 1 (exact Fisher $p=0.02$). No streak fallback was run on the vehicle, so these runs show the value of the fallback, not of \sys{} over the streak.

\textbf{Clean signs are flagged after patched ones.} The 15 signs of the 5 clean runs, which were not used for calibration, raised no flag. However, the clean sign 3 that follows two patched signs was flagged in 6 of 15 runs (Fisher $p=0.02$), where the flag only made a required stop come earlier. These flags point to a change in the vehicle's behavior after a fallback stop that the thresholds did not cover.

\section{Discussion}
\label{sec:disc}

\textbf{Key insights.} \textit{A fixed trigger is tied to one object detector, clean runs are enough to fit a trigger to the detector in use, and a low-cost flag can start a fallback stop in time or a heavy defense only when it is needed.}

\textbf{Limitations.} First, the thresholds belong to one detector, one site and one session, so clean runs must be collected again when any of them changes. Without this step, the false alarms rise to 35\% at new signs. Hence, \sys{} suits fixed routes at low speed, such as shuttles. Second, \sys{} reacts only to missed frames and confidence jumps. A patch that shifts the box while the confidence stays steady is not flagged. Similarly, when an attacker who knows the thresholds hides the sign in every third frame, \sys{} flags 92\% of the simulated runs in time for a hard stop at 20\,km/h but only 31\% at 25\,km/h. Third, the CARLA patches are pasted into the camera frames without scene lighting, and the vehicle test is a single session with five closed-loop runs per condition. Finally, we evaluated stop signs only, and other traffic signs are left for future work.

\section{Conclusion}
\label{sec:concl}

Broadly, this paper has investigated how to flag, in real time, a stop sign that an object detector first detects and then begins to miss because of a printed adversarial patch. We showed that a fixed trigger is tied to its object detector, as it raises false alarms in 93\% of the clean runs once the detector is changed. Our technique, \sys{}, instead fits the trigger from clean runs of the detector in use. It costs 23\us{} per frame, needs no attack data, and keeps the false alarms at or below 5\% on five object detectors on the design set. Furthermore, when \sys{} triggers a fallback stop in closed-loop CARLA runs at three new signs, the stop-line violations fall from 42\% to 25\%. On a small-scale vehicle (QCar2), the vehicle stopped at all 20 black- and white-patched signs with the fallback on, and it failed in all three runs with the fallback off. The cost of \sys{} is that clean runs are needed for each detector, site and session.

\bibliographystyle{IEEEtran}
\bibliography{refs_v2}

\end{document}